\documentclass[twocol]{ametsocV6.1.NOAMS}
\usepackage{color}

\makeatletter
\@ifundefined{linenomath*}{%
  \newenvironment{linenomath*}{\relax}{\relax}%
}{}
\@ifundefined{linenomath}{%
}{}
\makeatother

\usepackage[all]{background}
\SetBgContents{Preprint, 14 October 2026}
\SetBgPosition{8.5cm,-6.0cm}
\SetBgOpacity{1.0}
\SetBgAngle{-90.0}
\SetBgScale{2.0}

\title{The signal-to-noise paradox in initialised forecasts: A simple explanation}
\authors{Bo Christiansen\correspondingauthor{Bo Christiansen, boc@dmi.dk}, Rashed Mahmood, Andr\'e D\"usterhus and Shuting Yang}
\affiliation{Danish Meteorological Institute, Copenhagen \O, Denmark}

\abstract{
The signal-to-noise paradox is the situation where a model ensemble
mean correlates better with observations than with an individual
ensemble member, implying that the model has better skill predicting
the observations than predicting itself. The paradox
indicates that the signal-to-noise ratio is higher in observations than
in models, which is often taken as a sign of missing or misrepresented
processes in models. However, here we show that the signal-to-noise
paradox is ubiquitous in idealized initialised forecasts and
has a simple explanation. In idealized forecasts the model and
observations are governed by the same physics (perfect-model),
and initialisation is performed by adding symmetric zero-centered
random noise to the observations. Four simple stochastic systems are
studied: the H\'enon map, the logistic map, the Lorenz system, and a
simple autoregressive model for which analytical results can be
obtained. Numerical and analytical results all show the signal-to-noise
paradox for idealized forecasts and provide a deeper understanding of
initialised forecasts. The idealized initialisations directly impose a
truth-centered (over-dispersive) situation in which the model ensemble
is tightly distributed with the observations at the center. As the lead
time increases the indistinguishable (exchangeable, reliable) situation is approached
where observations and forecasts are drawn from the same distribution
and the paradox disappears. For the stochastic model the paradox is
most pronounced at initialisation, while for the chaotic models it is
most pronounced for intermediate lead times due to the divergence
of initial conditions.  Relaxing the truth-centered initialisation to
make the initialized ensemble less over-dispersive, we still obtain the
signal-to-noise paradox, but now less pronounced.
}

\begin{document}

\maketitle

\section{Introduction}

In many areas of climate and atmospheric science it has become standard
to use model ensembles for forecasts and studies of the past and present
climate. In such studies the skill of the ensemble is often measured
by comparing the ensemble mean to observations. When using correlation
as a measure of skill it is frequently found that the model predicts
observations better than it predicts itself.  This situation is known as
the signal-to-noise paradox and is diagnosed by the ratio of predictable
components, $R$, which is defined as the ratio of the correlation
between the ensemble mean and observations and the correlation between
ensemble mean and individual ensemble members.  Thus, $R>1$ indicates
the signal-to-noise paradox.

The signal-to-noise paradox was first observed by~\citet{Scaife2014}.
Values of $R$ larger than one have since been observed in
both seasonal~\citep{Baker2018,Athanasiadis2017}, and decadal
forecasts~\citep{Yeager2018,Scaife2018,Smith2020}, as well as in
historical experiments~\citep{Klavans2021,Christiansen2022}. See also
the summary in~\citet{Weisheimer2024}. Values of $R$ larger than
1 are found in temperature, sea-level pressure, and precipitation
with typical values ranging from 1 to 2 and maxima reaching up to 3
as reported in~\citet{Eade2014,Baker2018} for seasonal forecasts and
in~\citet{Yeager2018,Smith2019} for decadal forecasts. For the decadally
smoothed North Atlantic Oscillation the situation is more extreme and
values of $R$ around 10 are found~\citep{Smith2019,Christiansen2022}.

It turns out that under quite general
assumptions~\citep{Eade2014,Christiansen2022,Brocker2023}, $R$
depends on the signal-to-noise ratios of the model ensemble and the
observations. If the former is lower than the latter then $R>1$. An
alternative way to formulate it is that the predictable signal
relative to unpredictable chaos is larger in observations than in
models. One way this can happen is when the forced or predictable
signal in the model is underestimated~\citep{Siegert2016}. Thus,
$R>1$ is often seen as an indication that some processes are badly
represented turning the so-called paradox into a model problem.
Such model problems could be related to insufficient ocean-atmosphere
interactions~\citep{Zhang2021,Patrizio2025} or teleconnections between
the tropics and the extra-tropics~\citep{Scaife2018}.

Other explanations than model deficiencies have been
proposed. The paradox has, for example, been related to regime
behavior~\citep{Strommen2019,Zhang2019}.  Recently,~\citet{Mayer2021}
found $R>1$ in perfect-model prediction experiments with the Lorenz
system and~\citet{Mahmood2025b} demonstrated the signal-to-noise
paradox in initialised decadal predictions in a perfect-model setup.
See also~\citet{Weisheimer2024} for a recent discussion. In the present
paper we describe and demonstrate a simple mechanism that leads to the
signal-to-noise paradox even in idealized predictions.

In this study we revisit the signal-to-noise paradox in idealized
initialised predictions using simple models with deterministic
chaos or stochastic noise. By an idealized forecast, we understand a
system in which forecasts and observations are governed by the same
physics (perfect-model), and initialisation is performed by adding
symmetric zero-centered random noise to the observations (idealized
initialisation). Using these models and analytical arguments we show
that the signal-to-noise paradox is quite ubiquitous and has a simple
explanation. Our idealized initialisation is extreme, as it produces a
strongly over-dispersive ensemble. However, we show that this requirement
can be relaxed and that the signal-to-noise paradox is also found for
more reliable initialisations.  The full reliable ensemble, for which
the signal-to-noise paradox disappears, refers to the indistinguishable
or exchangeable situation, where the ensemble and observations can be
considered drawn from the same distribution. Full exchangeability for all parameters
and lead times is unlikely to appear in the presence of model errors.

We already here provide a simple qualitative explanation of the difference
between the situation immediately after initialisation and the situation
for long lead times. The two extreme situations are illustrated
schematically in Fig.~\ref{fig:schematic_simple}.  Immediately after
initialisation the ensemble mean is closer to the observations than most
of the individual ensemble members (Fig.~\ref{fig:schematic_simple},
top).  This holds for all initialisations and the correlation
between ensemble mean and the observations is therefore larger than
the correlation between the ensemble mean and the typical ensemble
member. Consequently, the signal-to-noise paradox ($R>1$) is present
immediately after initialisation. For large lead times, however, chaos
or stochasticity has deleted all memory of the initial conditions
(Fig.~\ref{fig:schematic_simple}, bottom).  Ensemble members and the
observations are then distributed identically over the attractor (for all
verification times). With no statistical distinction between observations
and ensemble members, the signal-to-noise paradox disappears ($R=1$).
Simultaneously, the skill disappears, both predictable components approach
0, and $R$ becomes erratic and less well-defined.  At intermediate lead
times, the behavior depends on the model: in the chaotic systems, $R$
rises to a maximum before decaying toward 1, whereas in the stochastic
model it decreases monotonically.  These arguments will be made
quantitative in the paper.

The paper is organized as follows. In section~\ref{sec:theory} we
describe the methods and theory:~\ref{sec:theory}\ref{subsec:models}
deals with the simple models and the design of the
simulations,~\ref{sec:theory}\ref{subsec:analytical} introduces
the analytical framework and derives some relevant results,
while ~\ref{sec:theory}\ref{subsec:rely_spread} discusses
an index of reliability.  Section~\ref{sec:numresults}
describes the results of the numerical simulations. In
subsection~\ref{sec:numresults}\ref{subsec:chaotic}
we present results from the chaotic models and in
subsection~\ref{sec:numresults}\ref{subsec:stochastic}
results from the stochastic model. In this subsection we also
summarize some analytical results for the stochastic model
(derivations of these results are relegated to the appendix). In
subsection~\ref{sec:numresults}\ref{subsec:relaxing} consider the
situation when the initialisation is less truth-centered and more
reliable.  The paper is closed with conclusions and discussions in
section~\ref{sec:conclusions}.

\section{Methods and theory}  \label{sec:theory}

In subsection~\ref{sec:theory}\ref{subsec:models} we describe
the simple models and the initialisation process and in
subsection~\ref{sec:theory}\ref{subsec:analytical} we provide some
general analytical results used to interpret the numerical experiments.
In subsection~\ref{sec:theory}\ref{subsec:rely_spread} we discuss the
numerical calculation of a reliability index and the ensemble spread.

\subsection{Models and initialisation} \label{subsec:models}

We consider four different simple models. The first three are
deterministic chaotic models, while the last is a very simple stochastic
(non-deterministic) model. The models with deterministic chaos are the
well known 3-variable Lorenz system~\citep{Lorenz1963} with the usual
parameters, the
H\'enon map~\citep{Henon1976}, and the logistic map~\citep{May1976}~\footnote{
The Lorenz system is defined by:
\begin{linenomath*}
\begin{align*}
    \dot{x} &= \sigma (y - x) \\
    \dot{y} &= \rho x - y - xz \\
    \dot{z} &= xy - \beta z .
\end{align*}
\end{linenomath*}
Here the dots indicate time derivatives. We sample the simulations at
time intervals of 0.1. The model is chaotic for the usual parameters:
$\sigma=10$, $\rho=28$, and $\beta=8/3$.  The H\'enon map is a quadratic
map,
\begin{linenomath*}
\begin{align*}
 x_{n+1} &=1-ax_n^2+y_n  \\
 y_{n+1} &= b x_n  ,
\end{align*}
\end{linenomath*}
which is chaotic with the parameters $a=1.4$, $b=0.3$. The logistic map,
\begin{linenomath*}
\begin{align*}
x_{i+1} = \lambda x_i(1-x_i), 
\end{align*}
\end{linenomath*}
is chaotic for $\lambda=3.8$.}. These three models are canonical
chaotic systems widely used as standard benchmarks and conceptual
frameworks in data science research, including studies of time-series
predictions~\citep{deOliveira2000,Ramadevi2022}, and in particular
studies of ensemble forecasting~\citep{Palmer1993,Lei2012,Daron2013}.
The stochastic model is the 1st order autoregressive (AR1) model $x_{n+1}
= a x_n + \xi$, where $\xi$ is independent Gaussian noise.  The AR1
model has the advantages that we can obtain analytical results for the
key features and that its parameters are easily interpreted.

We will in particular be interested in the idealized situation that
includes both a perfect model, i.e, we use the same model (with the
same parameters) for both forecasts and observations, and idealized
initialisations, i.e., where initialisations are performed by adding
symmetric zero-centered random noise to the observations. The protocol
is as follows. Having chosen a model we first generate a time series
$\vec{o}_1, \ldots \vec{o}_N$ to represent the observations at times $t_1,
\ldots  t_N$. Here $\vec{o}_i$ is a vector of dimension $d$, with $d=3,
2, 1$, and  $1$ for the Lorenz system, the H\'enon map, the logistic map,
and the AR1 model, respectively. For each time $t_i$ we now release $K$
initialised forecasts starting with $\vec{ o}_i + \vec{\psi}$, where
$\vec{\psi}$ is standard d-dimensional Gaussian noise with variance
$\sigma^2_\psi$. Thus, the forecasts at lead time 0 are centered around
the observations. The $N$ forecasts are now iterated or integrated (for
the Lorenz system) the required number of lead times into the future. We
repeat this $M$ times with different observations.  Thus, the randomness
in the forecasts comes both from the initialisations and the intrinsic
noise in the models related to the sensitivity to initial conditions in
the chaotic models and the explicit noise term in the AR1 model.

At the verification times $t_i$ the observations $\vec{o}_i$ are now
compared to the forecasts, $\vec{ f}^L_i$, initialised $L$ time-steps
before at $t_{i - L}$. This comparison is often done using the correlation
between identical components of $\vec{ o}_i$ and $\vec{f}^L_i$ over time.
For the Lorenz system and the H\'enon model with more than one variable
we focus on the first for the analyses.  From now on we denote the
chosen component of observations with ${\bf o} = (o_1, o_2, \ldots
o_N)$ and of the forecast with ${\bf f}^L_k = (f_{k,1}^L, f_{k,2}^L,
\ldots f_{k,N}^L)$.  Here, $L$ is the lead time and $k$ the ensemble
member. Occasionally, some indices may be dropped for clarity.

The idealized initialisations described above -- corresponding to
measurement noise -- produce a very over-dispersed ensemble and may
therefore be considered an extreme. In real forecasts there are many
ways to initialise the ensemble depending, e.g., on the time scale
under consideration. In Numerical Weather Prediction attempts are made
to make the ensemble reliable at initialisations, but these methods
(including data assimilation and singular vector perturbations) are not
perfect. This is documented, e.g., in~\citet{Demaeyer2022} which tests
such methods in a controlled setting. An example from ECMWF can be seen
in Fig. 8 of~\citet{Haiden2024}, where an over-dispersive situation is
found just after initialisation, which then develops into a more reliable
situation for larger lead times.

For forecasts on interannual to decadal scales, initial conditions
can be obtained using the atmospheric states from different days of
a control run~\citep{Branstator2010} or by adding random noise to the
atmosphere~\citep{Liu2019,Mahmood2025b} leaving the ocean untouched. The
latter type of initialisation corresponds to the idealized initialisations
we use.  Often methods based on, e.g., nudging or Kalman filtering,
are used for seasonal-to-decadal predictions~\citep{Polkova2019,
Garcia-Oliva2024} and sometimes random noise is added to the nudged
states~\citep[see, e.g.,][]{Bilbao2021,Mahmood2025}. \citet{Verfaillie2021}
found -- in a multi-model setting -- that decadal forecasts are
over-dispersive in many geographical regions (in particular in the
Northern Hemisphere) in the first year after initialisation, while for
years 1--5 almost all the regions show under-dispersive behavior.

So although in some cases efforts are made to make the initialisation
reliable, these efforts are not completely successful. In
subsection~\ref{sec:numresults}\ref{subsec:relaxing} will see that
the signal-to-noise paradox appears also in situations where the
initialisations are less over-dispersive than in the idealized case.

\subsection{The analytical framework}  \label{subsec:analytical}

In this subsection, we describe the analytical framework used to
interpret the model experiments in the next section. Here we consider
a fixed lead time.

We write the observations as ${\mathbf o} ={\mathbf O} + {\bm
\xi}_o$. Boldface symbols indicate time series (vectors) of length)
$N$.  Here, ${\mathbf O}$ is the forced or predictable signal in the
observations and ${\bm \xi}_o$ is independent noise.  Let $\sigma^2_O$ and
$\sigma^2_{\xi_o}$ be the variances of ${\mathbf O}$ and ${\bm \xi_o}$,
respectively.  Likewise, we have for the ensemble members ${\mathbf
f}_k = {\mathbf F} + {\bm \xi}_f$, $k=1,2 \ldots  K$.  The forced
or predictable signal in the model is ${\mathbf F}$, ${\bm \xi_f}$ is
independent noise, $\sigma_F^2$  is the variance of ${\mathbf F}$, and
$\sigma^2_{\xi_f}$ is the variance of the noise ${\bm \xi_f}$. Similar
statistical models have been used before for the interpretation of ensemble
modelling~\citep{Siegert2016,Zhang2019,Vitart2021,Christiansen2019,Christiansen2022}.

We can estimate $\sigma_F^2$ as the variance of the ensemble mean and
$\sigma^2_{\xi_f}$ as the variance of the residuals. For the observations
we estimate $\sigma^2_O$ as the variance of the part of the observations
that are linearly congruent to the ensemble mean and $\sigma^2_{\xi_o}$
as the variance of the part that is not~\citep{Christiansen2022}.  It is
important to note that the parameters of this simple statistical model --
both those related to the model, but also those related to observations --
depend on the lead time. For example, the total variance of observations,
$\sigma^2_o$, is always equal to $\sigma^2_O  + \sigma^2_{\xi_o}$.
Immediately after all  the initialisation the ensemble mean is very close
to the observations and $\sigma^2_{\xi_o}=0$. However, for long lead
times the ensemble mean is always close to the center of the attractor
and $\sigma^2_O \approx 0$.

\begin{figure}[h!]
 \center
	\includegraphics[width=\columnwidth]{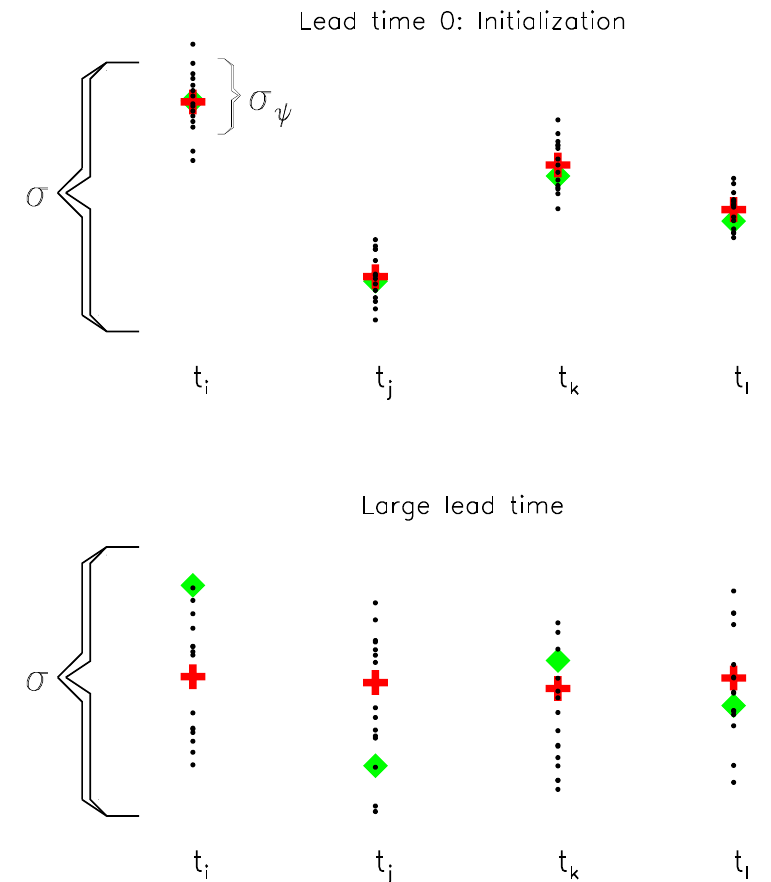}
\caption{
Both panels show model and observations for the same 4 verification
times, $t_i,t_j,t_k,t_l$. Observations are shown with large green diamonds,
ensemble members with small black bullets, and ensemble means with large
red crosses. Top: Just after initialisation (model initialised at
$t_i,t_j,t_k,t_l$, $L=0$). Ensemble members are distributed around the
observations (truth-centered, over-dispersive) with spread $\sigma_\psi$, and the ensemble
mean is very close to observations. Observations fill the span of the
attractor, $\sigma$. Bottom: The same verification times but now for a
large lead time (model initialised at $t_{i-L},t_{j-L},t_{k-L},t_{l-L}$
with $L>>1$): Observations and ensemble members are distributed
identically over the span of the attractor (indistinguishable
situation, reliable). The ensemble means are close to the center of the attractor.
\label{fig:schematic_simple}
}
\end{figure}

From~\citet{Christiansen2022} expressing the correlations
in terms of signal-to-noise ratios:
\begin{linenomath*}
\begin{eqnarray}  \label{eq:corr}
  cor({\mathbf o}, \overline{\mathbf f}) =
        \frac{1}{\sqrt{1+ \sigma^2_{\xi_o}/\sigma^2_O}\sqrt{1+ \frac{1}{K}\sigma^2_{\xi_f}/\sigma^2_F}} & \text{and}  \nonumber \\
        cor({\mathbf f}_k, \overline{\mathbf f}) = 
	  	 \frac{1}{\sqrt{1+\sigma^2_{\xi_f}/\sigma_F^2}\sqrt{1+\frac{1}{K}\sigma^2_{\xi_f}/\sigma_F^2}}  . 
\end{eqnarray}
\end{linenomath*}
Here, $\overline{\mathbf f}$ is the ensemble mean of the forecasts.
The expression for $cor({\mathbf f}_k, \overline{\mathbf f})$ holds in
the out-of-sample situation, where the ensemble member is excluded from
the calculation of the ensemble mean.  In practical situations, as in
section~\ref{sec:numresults}, the ensemble mean of $cor({\mathbf f}_k,
\overline{\mathbf f})$ is used.  The two correlations in Eq.~\ref{eq:corr}
are often known as the predictable component of the observations and
the predictable component of the model, respectively.

The ratio of predictable components -- a measure of the signal-to-noise
paradox -- is then given as the ratio of the correlations:
\begin{linenomath*}
\begin{equation}  \label{eq:paradox}
       R= cor({\mathbf o}, \overline{\mathbf f})/cor({\mathbf f}_k, \overline{\mathbf f}) =
                 \frac{\sqrt{1+\sigma^2_{\xi_f}/\sigma_F^2}}{\sqrt{1+\sigma^2_{\xi_o}/\sigma_O^2}}  .
\end{equation}
\end{linenomath*}

There are two simple extreme assumptions for an ensemble of independent
models which have been applied when comparing model ensembles to
observations. The first is the truth-centered assumption where the
ensemble is centered around the observations, i.e., the models can be seen
as the truth polluted by noise. In this case $\sigma^2_{\xi_o}=0$ and from
Eq.~\ref{eq:paradox} we have $R>1$. The second is the indistinguishable
interpretation in which the observations and the models all are assumed
to be drawn from the same distribution~\citep{Christiansen2020}. Here,
$\sigma^2_{\xi_o}/\sigma^2_O = \sigma^2_{\xi_f}/\sigma_F^2$ and from
Eq.~\ref{eq:paradox} we get $R=1$.

The situation immediately after an idealized initialisation
is truth-centered with $\sigma^2_{\xi_f}=\sigma^2_\psi$, $\sigma^2_{\xi_o}=0$, and
$\sigma_F^2=\sigma^2_O=\sigma^2$, where $\sigma$ is the span of the
attractor (top panel in Fig.~\ref{fig:schematic_simple}).  Therefore,
for large $K$, we have from Eq.~\ref{eq:corr}:
\begin{linenomath*}
\begin{eqnarray}  \label{eq:corr_init}
  cor({\mathbf o}, \overline{\mathbf f}) =1 & \text{and} & cor({\mathbf f}_k, \overline{\mathbf f}) = 
		 \frac{1}{1+\sigma^2_\psi/\sigma^2}  . 
\end{eqnarray}
\end{linenomath*}
And therefore
\begin{linenomath*}
\begin{equation} \label{eq:R_init}
  R=\sqrt{1+ \sigma^2_\psi/\sigma^2}  .
\end{equation}
\end{linenomath*}
This means that right after the initialisation the $R>1$ and the tighter
the initialisation is (smaller $\sigma^2_\psi$) the closer $R$ is to $1$.
Note, that this result is a direct effect of the idealized initialisation
and does not depend on the forecast model.

For long lead times when deterministic chaos or stochastic processes have
washed out the memory, we approach the indistinguishable interpretation
with $\sigma^2_{\xi_f} \approx \sigma^2_{\xi_o} \approx \sigma^2$,  $\sigma^2_O \approx
\sigma_F^2 \approx 0$ and $R \sim 1$. At the same time the signals disappear and
the uncertainty increases.  So what happens between initialisation and the
longest lead times?  Systems with deterministic chaos are characterized
by divergence of initial conditions.  The strength of this divergence
is given by the Lyapunov exponent $\lambda$, and we therefore expect that
for short lead times we will have $\sigma^2_{\xi_f}=\lambda^{2L} \sigma^2_\psi$ 
and Eq.~\ref{eq:R_init} becomes
\begin{linenomath*}
\begin{equation} \label{eq:R_chaos}
	R \approx \sqrt{1+ \lambda^{2L}\sigma^2_\psi/\sigma^2}  .
\end{equation}
\end{linenomath*}
Note that this is an approximate equation: $\lambda$ measures the average
divergence of trajectories over the whole attractor.  Different regions
of the attractor might show different ratios of divergence or convergence,
and the Lyapunov exponent might be different for different variables.
A system has as many Lyapunov exponents as it has dimensions, and typically
only the largest are larger than 1.  If the system has a saddle point,
trajectories may initially converge before eventually diverging.
See~\citet{Eckhardt1993} and~\citet{Huai2017} for discussions of the
Lyapunov exponent in the Lorentz system.

Thus, the following picture emerges for a chaotic system: For lead
time 0 the ratio of predictable components, $R$, is slightly larger
than 1, for short lead times $R$ grows, and at some lead time $R$
begins to decrease to eventually approach 1. For a stochastic system
without deterministic chaos we expect $R$ to monotonically decay from
its positive value at initialisation to 1 for long lead times (see
section~\ref{sec:stochastic}).

\subsection{Reliability index and ensemble spread}  \label{subsec:rely_spread}

To numerically differentiate between the truth-centered and the
indistinguishable interpretation we consider for each lead time, L, the
rank histogram of $o_i$ among $f_{k,i}$, $k=1, 2, \ldots K$ calculated
over all $i$~\citep{Hamill2001}.  In the indistinguishable situation --
where we have exchangeability of observations and ensemble members --
the rank histogram is flat, while in the truth-centered situation
the rank histogram consists of a single peak in the center. Thus,
in the indistinguishable situation the ensemble is reliable, while
it is over-dispersed and far from reliability in the truth-centered
situation. As a compact measure of reliability, we use the distance
(here the Earth Mover Distance, see, e.g.,~\citet{Dusterhus2012})
between the rank histogram under consideration and the truth-centered
histogram~\citep{Christiansen2020}. The index is scaled to be
1 in the truth-centered situation and 0 in the indistinguishable
situation. Thus, it corresponds basically to an inverted version of
the SI-index from~\citet{Wilks2019}.  There are other measures for
reliability, such as the error-spread relationship or the slope of the
reliability diagram. While these measures do not always agree as discussed
in~\citet{Strommen2023},~\citet{Roberts2026}, and~\citet{Dirkson2026},
we have confirmed that they give consistent results in the present study.
See also section~\ref{sec:numresults}\ref{subsec:chaotic}.

We use the inter-model variance of the forecasts $f_{k,i}$ averaged over
all $i$ as a measure of spread of the forecasts. The measure is calculated
for each lead time, $L$, and scaled so that it equals 0 when the spread of
the forecasts is zero, and 1 when the forecasts span the entire attractor.

\section{Numerical results for the chaotic systems} \label{sec:numresults}

In subsection~\ref{sec:numresults}\ref{subsec:chaotic} we discuss the
numerical results for the chaotic models, while we address the stochastic
model in subsection~\ref{sec:numresults}\ref{subsec:stochastic}.

\subsection{Numerical results for the chaotic systems} \label{subsec:chaotic}

In this section we describe the results for the logistic map, the H\'enon
map and the Lorenz system. All three models give the same general picture.
We begin with the logistic map which is the simplest and therefore shows
the least noisy results. For all models we make tight initialisations by
choosing a $\sigma^2_\psi$ that makes the ratio $\sigma^2_\psi/\sigma^2
\approx 0.01$. Here $\sigma^2$ is determined as the variance obtained
from a long simulation.

\begin{figure}
 \center
 \includegraphics[width=\columnwidth]{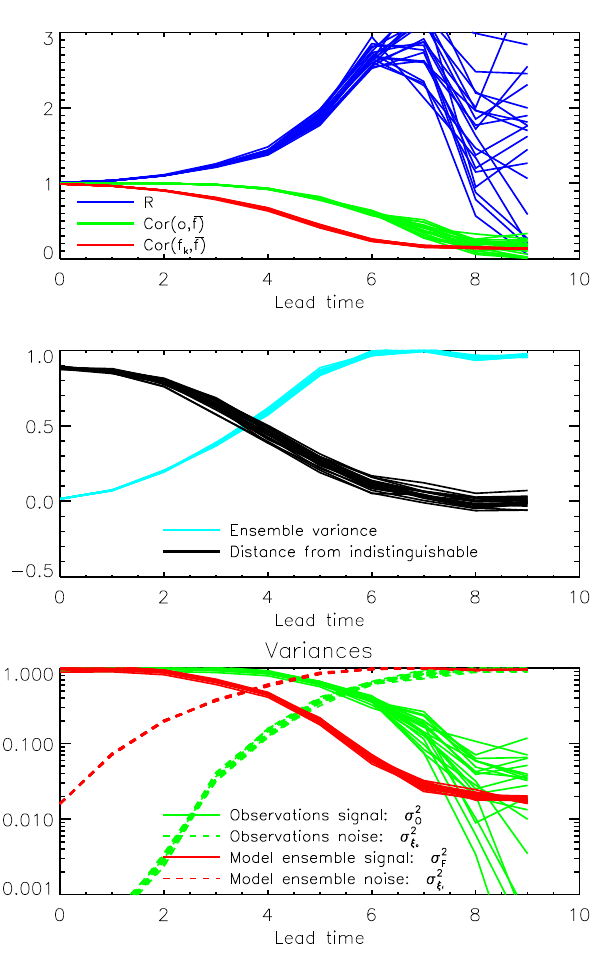}
\caption{
Key measures as function of lead time for the logistic map. Parameters
are $\sigma^2_\psi =0.001$, $\lambda=3.8$,  $N=K=200$, $M=20$. Upper
panel: The ratio of predictable components $R$ (blue), the correlation
between the ensemble mean and the observations (green, the predictable
component of the observations, $cor({\mathbf o}, \overline{\mathbf f})$),
and the correlation between the ensemble mean and the individual ensemble
members (red, predictable component of the model, $cor({\mathbf f}_k,
\overline{\mathbf f})$).  Middle panel: The scaled variance of the
ensemble (cyan) and the reliability index measuring the distance from
the truth-centered situation (black). Lower panel: The four variances
(variables) of the simple statistical model: $\sigma^2_O$ (full
green), $\sigma^2_{\xi_o}$ (dashed green), $\sigma^2_F$ (full red),
and $\sigma^2_{\xi_f}$ (dashed red). All normalized with the square
width of the attractor, $\sigma^2$.
\label{fig:logistic_R} 
}
\end{figure}

The predictable components of the model, $cor({\mathbf f}_k,
\overline{\mathbf f})$, and the observations, $cor({\mathbf
o}, \overline{\mathbf f})$, are shown in the top panel of
Fig.~\ref{fig:logistic_R}, together with the ratio of the predictable
components, $R$, as function of lead time. Just after the initialisation
both correlations are very close to 1 with $cor({\mathbf f}_k,
\overline{\mathbf f})$ being a bit smaller than $cor({\mathbf o},
\overline{\mathbf f})$ in accordance with Eq.~\ref{eq:corr_init}.
The ratio of the predictable components, $R$, is therefore slightly
greater than one in agreement with Eq.~\ref{eq:R_init}. When the lead time
increases both predictable components decrease, with  $cor({\mathbf o},
\overline{\mathbf f})$ decreasing faster. This leads to an increase in $R$
(Eq.~\ref{eq:R_chaos}) which grows to a maximum of approximately 2.8 at
lead time 7. For longer lead times the predictable components are almost
equal and at the same time approach zero. This means that $R$ approaches
1, but with large spread due to the small values of $cor({\mathbf o},
\overline{\mathbf f})$ and its relatively large spread~\footnote{The
spread in $cor({\mathbf o}, \overline{\mathbf f})$ is larger than the
spread in $cor({\mathbf f}_k, \overline{\mathbf f})$ as we are actually
using the ensemble mean of $cor({\mathbf f}_k, \overline{\mathbf f})$
as mentioned previously.}.

The middle panel in Fig.~\ref{fig:logistic_R} shows the spread
in the model ensemble (blue curve) together with the reliability
index (distance from the indistinguishable situation, black curve).
For short lead times we are in the truth-centered, over-dispersed
situation (values of the reliability index near 1).  As explained in
section~\ref{sec:theory}\ref{subsec:analytical}, this is due to the
idealized initialisation, which put the observations (statistically) at
the center of the model ensemble.  At the same time the ensemble spread
(blue curve) is very small due to the tight initialisation. When the
lead time increases, the truth-centered situation gradually changes
into the indistinguishable (or exchangeable) situation corresponding
to a reliable ensemble, which is obtained for the longest lead times
(values of the reliability index near 0).  Similarly, the spread of the
model ensemble (blue curve) increases and for the longest lead times
the ensemble fills the whole phase-space (see also the schematic in
Fig.~\ref{fig:schematic_simple}).  We have confirmed that a monotonic
transition with lead time from the truth-centered situation to the
indistinguishable (exchangeable) situation is also obtained if we use
the error-spread relationship or the slope of the reliability diagram
as measures of the reliability.

Note that while the reliability index changes monotonically with
lead time, we find that $R$ has a maximum. This maximum is obtained
for a lead time around 6-7 where the reliability index is small,
indicating an almost reliable situation.  Under the analytical
framework of subsection~\ref{sec:theory}\ref{subsec:analytical} the
square of the error-spread ratio can be written as $((\sigma^2_O-
\sigma^2_X)^2 + \sigma^2_{\xi_o})/\sigma^2_{\xi_x}$.  See also Eq. 7
in~\citet{Strommen2023} and Eq. 10 in~\citet{Roberts2026}. Like $R$, this
ratio is 1 in the indistinguishable situation, but it clearly measures
something different from $R$. Note that both $R$ and the error-spread
ratio can be 1 in other situations than the interchangeable. They can
also be very different; it can be seen that $R$ is unbounded under the
constraint that the error-spread ratio is 1.

The bottom panel in Fig.~\ref{fig:logistic_R} shows how the four variances
(parameters) of the simple statistical model develop with lead time. For
short lead times both observations and model ensemble are dominated by
the signal and contain almost no noise. As lead time increases the noise
takes over and becomes dominant around the lead time when the maximum
$R$ is reached. For the longest lead times the noise totally dominates
both the observations and the model ensemble.  Correspondingly, the
signal-to-noise ratio for both the observations and the model ensemble
(not shown) is high at short lead times and decreases monotonically
as lead time increases. For short and intermediate lead times, the
signal-to-noise ratio is higher in the observations than in the model
ensemble, whereas the ratios converge at longer lead times.

\begin{figure}
 \center
 \includegraphics[width=\columnwidth]{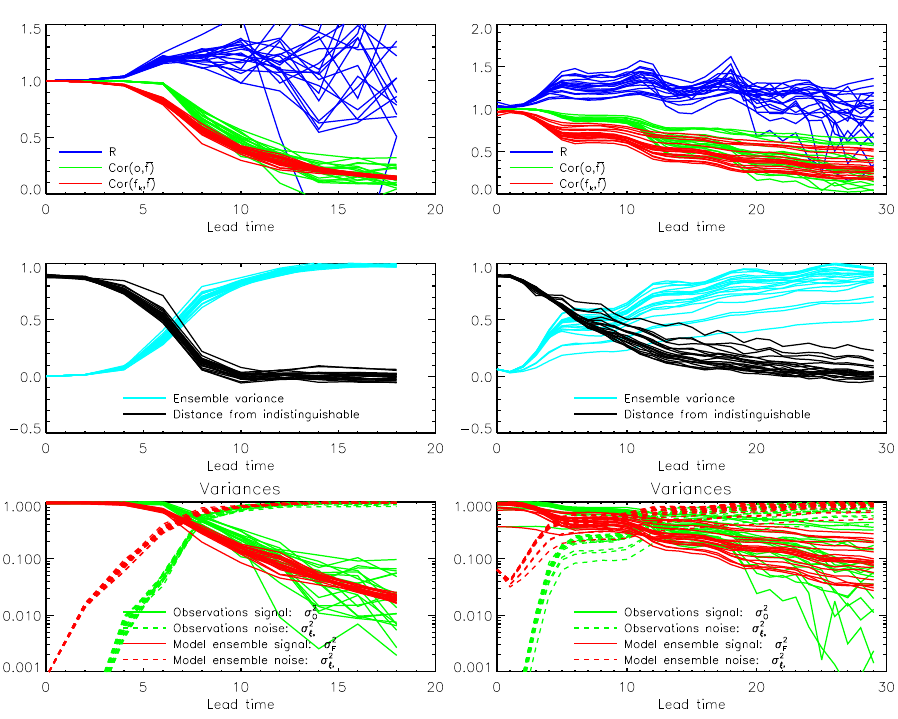}
\caption{
As Fig.~\ref{fig:logistic_R} but for the H\'enon model
(left, $\sigma^2_\psi=0.005$) and the Lorenz system (right, $\sigma^2_\psi
=4$).
\label{fig:rest_R} 
}
\end{figure}

Similar results as function of lead time for the H\'enon map and the
Lorenz system are shown in Fig.~\ref{fig:rest_R}.  The results are
structurally very similar to those of the logistic map, but now with
maximum values of $R$ around 1.3 for the H\'enon map and 1.4 for the
Lorenz system.

Magnitudes of $R$ around 1.4 are found in the Lorenz system
and the H\'enon map while values around 3 are found for
the logistic map. For the AR1 model the equation for $R$ in
section~\ref{sec:numresults}\ref{subsec:stochastic} gives a maximum of
$\sqrt{2}$. These values are not far from the typical values reported
in real forecast systems, although much larger values are found for the
North Atlantic Oscillation.

There is some variability between the $M=20$ different experiments for all
the models, but in particular for the Lorenz system.  This variability
is due to the finite number of ensemble members ($K=200$) and number
of forecasts ($N=200$), which, although chosen to be large to suppress
sampling variability and enable clear comparison with analytical results,
still introduce uncertainty.  The variability decreases when these
numbers are increased further. Conversely, for more realistic values
such as $N=50$ and $K=50$ the variability is substantially larger,
and values $R > 3$ can easily be found.

All the numerical results in this section are in
excellent agreement with the analytical considerations in
section~\ref{sec:theory}\ref{subsec:analytical}.

\begin{figure}
 \center
 \includegraphics[width=\columnwidth]{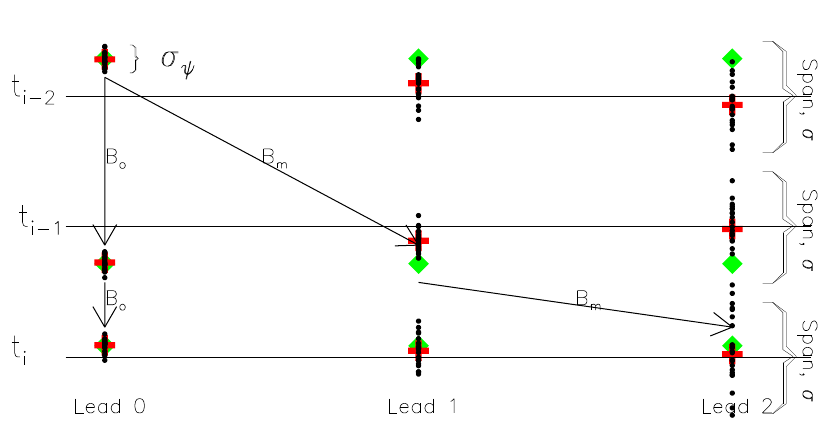}
\caption{
Schematic of the initialised forecast. To consider the verification at
$t_{i}$ for $L=2$ we need to relate observations and models to their
common ancestor, $o_{i-2}$, at the time of initialisation, $t_{i-2}$.
Large green diamonds are observations.  Black dots are individual forecast
ensemble members, large red crosses are ensemble means.  Observations are
simply mapped from $t_{i-2}$ to $t_{i-1}$ and from $t_{i-1}$ to $t_{i}$
with the time marching operator $B_o$ (Eq.~\ref{eq:ar1_model}, left),
so $o_{i}=B_o(B_o(o_{i-2}))$.  Each ensemble member is mapped with
$B_f$  (Eq.~\ref{eq:ar1_model}, right) from $t_{i-2}$, where they are
initialised, to $t_{i-1}$ where they correspond to lead time 1. Again,
they are mapped from $t_{i-1}$ to $t_{i}$, where they correspond to lead
time 2, so $f_{i}=B_m(B_m(o_{i-2}+ \psi))$. For lead time 0 the ensemble
members are initialised and therefore distributed tightly around the
observations corresponding to the truth-centered distribution. The
repeated application of the operators increase the spread of the
distribution and mixes the observations and ensemble members leading
eventually to the indistinguishable situation for longer lead times.
\label{fig:schematic} 
}
\end{figure}

\subsection{Numerical results for the  1st order autoregressive model} \label{subsec:stochastic}

We now consider a very simple model where both forecasts and observations
follow a 1st order autoregressive model. Thus, 
\begin{linenomath*}
\begin{eqnarray} \label{eq:ar1_model}
o_{i+1} =  a_o o_i + \xi_o & \text{and} & f_{i+1} =  a_f f_i + \xi_f  . 
\end{eqnarray}
\end{linenomath*}
Here, $\xi_o$ and $\xi_f$ are independent Gaussian noise terms. Values
of $a_o$ and $a_f$ are in the interval 0--1 and represent memory; larger
values indicate larger memory.

We want to compare $o_i$ with the forecast $f^L_i$ which is initialised
$L$ time steps before: $f^L_{i-L}= o_{i-L} + \psi$, where $\psi$ is
Gaussian white noise with variance  $\sigma^2_\psi$. See the schematic
in~Fig~\ref{fig:schematic}.  In particular, we are interested in the
correlations between $f^L_i$ and $o_i$ over time $i$.

The derivations and results in the general situation where the model does
not have to be perfect, i.e., when $a_o$ and $a_f$ or $\sigma^2_{\xi_o}$
and $\sigma^2_{\xi_f}$ are different, are given in the appendix.  Here we
present the most important results for a perfect model with $a_o=a_f=a$
and $\sigma^2_{\xi_o}=\sigma^2_{\xi_f} = \sigma^2_{\xi}$.

With $\sigma^2=\sigma^2_{\xi}/(1-a^2)$ we get $var(f^L) = \sigma^2 + a^{2L}\sigma^2_\psi $ and:
\begin{linenomath*}
\begin{equation}  \label{eq:ar1_r}
 R  = \sqrt{1+ a^{2L} \sigma^2_\psi/\sigma^2},
\end{equation}
\end{linenomath*}
\begin{linenomath*}
\begin{equation}  \label{eq:ar1_corobs}
cor(\overline{f}_i^L,o_i)= a^L,
\end{equation}
\end{linenomath*}
\begin{linenomath*}
\begin{equation} \label{eq:ar1_cormodel}
cor(\overline{f}_i^L,f_i^L) = a^L/\sqrt{1+a^{2L}\sigma^2_\psi/\sigma^2}, 
\end{equation}
\end{linenomath*}
and
\begin{linenomath*}
\begin{equation} \label{eq:ar1_coeff}
cor(f^L_i,f^L_{i-1}) = \frac{a^{2L+1}}{1 + a^{2L} \sigma^2_\psi/\sigma^2}.
\end{equation}
\end{linenomath*}
For all expressions the noise variances only enter through the
ratio $\sigma^2_\psi/\sigma^2$. Note, that Eq.~\ref{eq:ar1_r}
becomes Eq.~\ref{eq:R_chaos} with $a=\lambda$ and the similarity of
Eqs.~\ref{eq:ar1_corobs} and~\ref{eq:ar1_cormodel} with the expressions
in Eq.~\ref{eq:corr_init} for $L=0$.

\begin{figure}
 \center
 \includegraphics[width=\columnwidth]{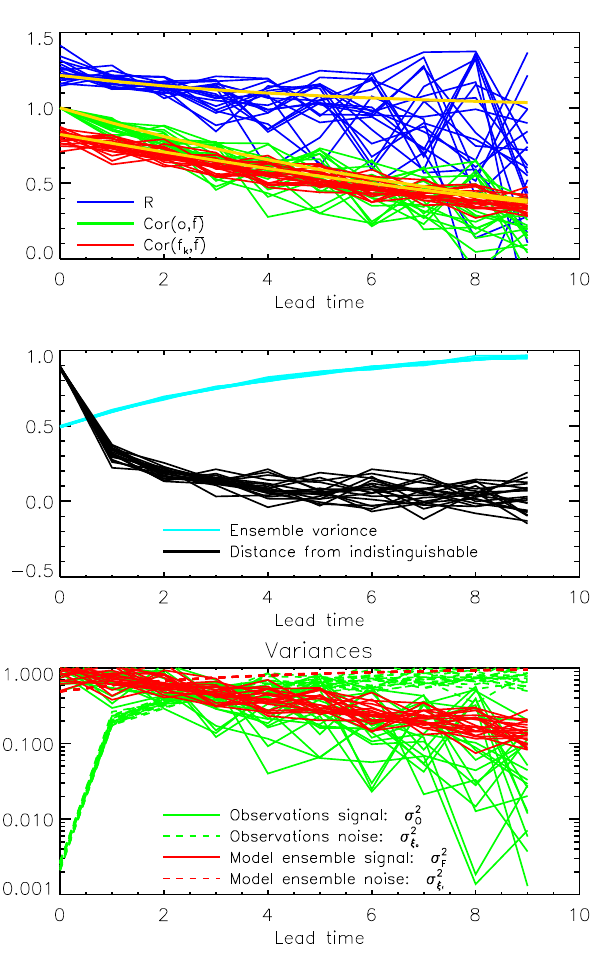}
\caption{
As Fig.~\ref{fig:logistic_R} but for the AR1 model. Parameters:
$a=0.9$, $\sigma^2_{\xi}=0.2$, and $\sigma^2_\psi =0.5$. Full
golden curves in upper panel are the analytical values from
Eqs.~\ref{eq:ar1_r},~\ref{eq:ar1_corobs}, and~\ref{eq:ar1_cormodel}.
\label{fig:AR1_R} 
}
\end{figure}

We see from Eq.~\ref{eq:ar1_r} that $R$ always is larger than 1 and
decreases monotonically towards 1 with increasing lead time.  The larger
the memory $a$ is, the slower is the decrease of $R$. The predictable
component of the observations, $cor(\overline{f}_i^L,o_i)= a^L$, decreases
exponentially towards 0 with lead time and the speed of the decay
depends on the  memory, $a$.  The predictable component of the model,
$cor(\overline{f}_i^L,f_i^L)$, also decays towards zero with increasing
lead time but is always smaller than $cor(\overline{f}_i^L,o_i)$.

The numerical simulations of the AR1 model are shown in
Fig.~\ref{fig:AR1_R}. Here we have used a less tight initialisation
than in the numerical simulations of the chaotic models to be
able to follow the decay of $R$. The analytical results from
Eqs.\ref{eq:ar1_r},~\ref{eq:ar1_corobs} and~\ref{eq:ar1_cormodel} are
also shown in the upper panel in Fig.~\ref{fig:AR1_R} with full golden
curves. The numerical and analytical results agree extremely well as
should be expected as the analytical derivations are free of assumptions.

The largest difference between the AR1 model and the chaotic models
(Figs.~\ref{fig:logistic_R} and~\ref{fig:rest_R}) is that $R$ decreases
monotonically in the AR1 model while it has a local maximum for the
chaotic models.  Also, note that the ensemble spread (black curves
in middle panels of Figs.~\ref{fig:logistic_R},~\ref{fig:rest_R} and
~\ref{fig:AR1_R}) grows exponentially for the chaotic models, while
it grows slower for the AR1 model. These differences are due to the
exponential divergence of initial conditions characterizing chaotic
systems.

\subsection{Relaxing the truth-centered initialisation} \label{subsec:relaxing}

The previous numerical results were obtained with the truth-centered
idealized initialisation.  This situation is extreme, as discussed
in subsection~\ref{sec:theory}\ref{subsec:models}.  Here we present
additional experiments to demonstrate the effect of relaxing the
initialisation to make the initial ensemble less over-dispersive and
more reliable.

This is done by generating both observations and ensemble members by
adding noise to a control integration~\citep{Demaeyer2022}. As above,
we add symmetric zero-centered noise with the variance $\sigma^2_\psi$
to the ensemble members. Now, we additionally add the same kind of
noise  with variance $\alpha\sigma^2_\psi$ to the observations.  Thus,
for $\alpha=0$ we have the truth-centered initialisation, while for
$\alpha=1$ we have a fully reliable initialisation.

\begin{figure}
  \center
  \includegraphics[width=\columnwidth]{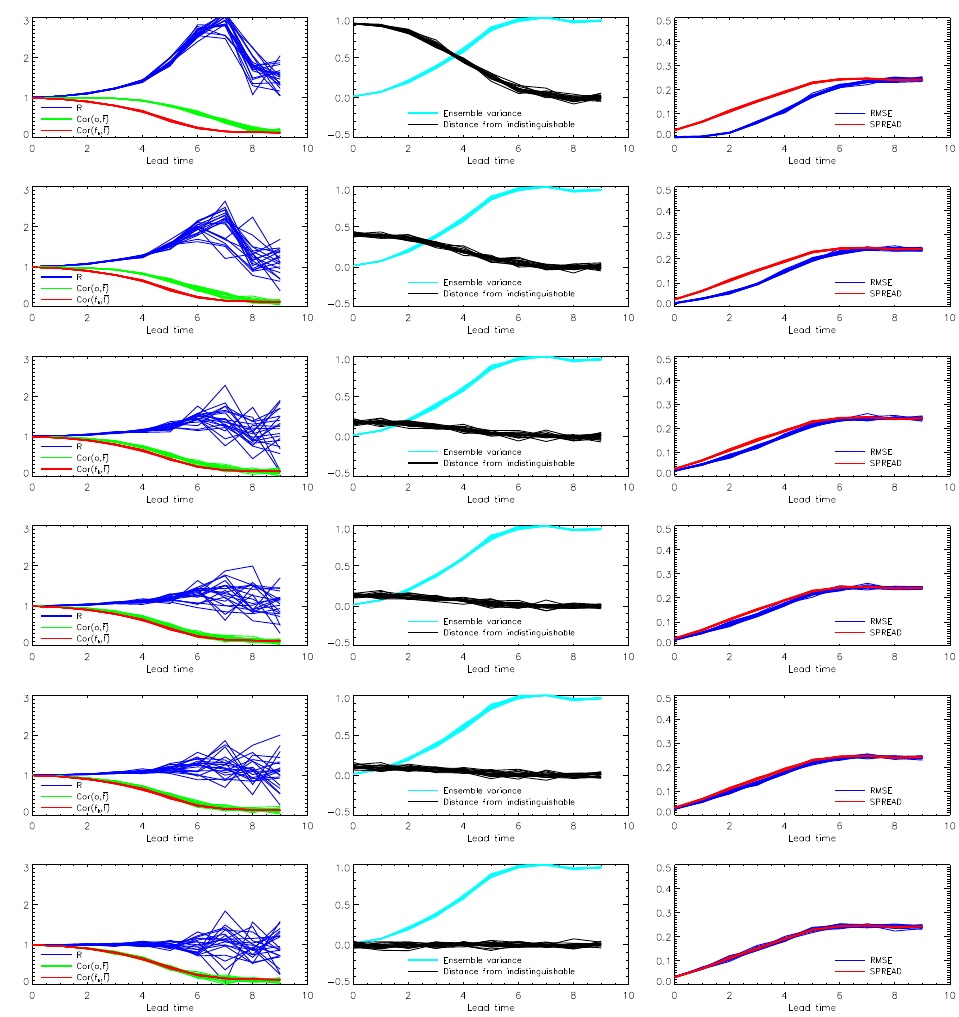}
\caption{
Logistic map. Two leftmost columns show same measures as
the two topmost panels in Fig.~\ref{fig:logistic_R}, rightmost column shows the root-mean-square
error and spread.  Parameters are $\sigma^2_\psi =0.001$, $\lambda=3.8$,
$N=K=500$, $M=20$ as in Fig.~\ref{fig:logistic_R}. But now there are also
noise with variance $\alpha\sigma^2_\psi$ on observations. From top:
$\alpha=0$ (truth-centered situation),$\alpha=0.50$, $\alpha=0.75$, $\alpha=0.80$,
$\alpha=0.85$, and $\alpha=1$ (corresponding to fully reliable ensemble).
\label{fig:logistic_alpha}
}
\end{figure}

Figure~\ref{fig:logistic_alpha} shows the effect of increasing the
reliability of the initialisations in the Logistic map. The top row shows
the truth-centered initialisation ($\alpha=0$, strongly non-reliable) and
the bottom row is with a fully reliable initialisation ($\alpha=1$). The
other rows show results for increasing reliability. Values of $R$
(left row) larger than 1 can be found for almost all values of $\alpha$
except for those very close to 1, although the maximum value of
$R$ decreases with $\alpha$. The reliability increases as expected
with increasing $\alpha$ both when measured with our index based
on the rank-histogram (black curve, middle row) and when measured by
comparing the root-mean-square error to the root-mean-square spread (full
reliability when identical). The error-spread relation is often used as
a measure of unconditional reliability~\citep[see, e.g.,][]{Roberts2026}.

\begin{figure}
  \center
  \includegraphics[width=\columnwidth]{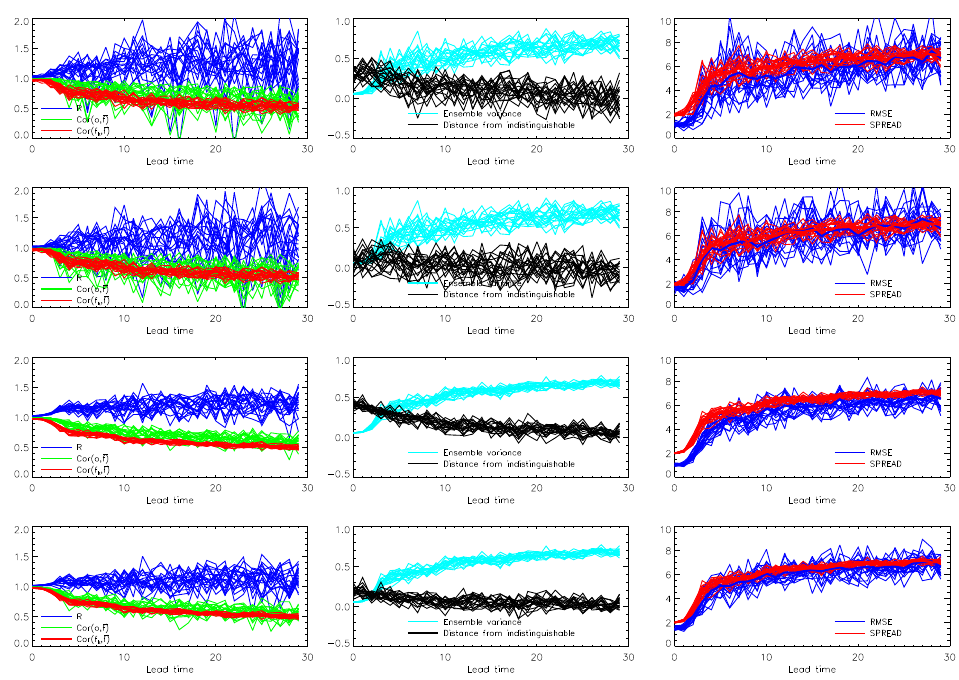}
\caption{
Lorenz system. Same measures as in Fig.~\ref{fig:logistic_alpha}. 
Parameters as in Fig.~\ref{fig:rest_R}, but now also noise
on observations. Top two rows: $\alpha=0.5$, $\alpha=0.75$ with $K=24$
and $N=20$. Bottom two panels: $\alpha=0.5$, $\alpha=0.75$ with $K=100$
and $N=80$.
\label{fig:lorenz_alpha}
}
\end{figure}

The same general picture is found for the H\'enon model (not shown)
and the Lorenz system (Fig~\ref{fig:lorenz_alpha}). Thus, we can have
$R>1$ for finite lead time, even when the initialisation is far from
the idealized truth-centered situation. Furthermore, the ensemble can appear 
quite reliable in these situations, according to both the spread-error measure
or the rank-histogram based index.

In Fig.~\ref{fig:logistic_alpha} we used $N=K=500$ and in the figures
in the previous subsections we used $N=K=200$. These large values of
the ensemble size and the number of forecasts (cases) were chosen to
suppress sampling noise, but even in Fig.~\ref{fig:logistic_alpha}
there is sampling noise, as can be witnessed by the difference between
the 20 different realizations. In realistic situations these numbers are
typically much smaller: $K=24$, $N=20$ in \citet{Eade2014}, $K=10$, $N=45$
in~\citep{Mahmood2025b}, and $K=100$, $N=80$ in~\citet{Roberts2026}.  For
such values there are large sample uncertainties, and $R$ can fluctuate
considerably and, e.g., be less than 1 for small lead times before it
begins to grow. This is demonstrated in Fig.~\ref{fig:lorenz_alpha},
where results are shown for both $K=24$ and $N=20$ as well as for $K=100$
and $N=80$. There is a related ongoing discussion about the statistic
significance of values of $R$ \citep{Brocker2026,Roberts2026}.

\citet{Roberts2026} discuss the signal-to-noise paradox in medium range
forecasts with a Numerical Weather Prediction model. Their Fig. 3 shows
$R$, the predictable components, and the root-mean-square error and spread
for the North Atlantic Oscillation. These results compare well with our
results in Figs.~\ref{fig:logistic_alpha} and~\ref{fig:lorenz_alpha}
for larger values of $\alpha$: $R$ increases with lead time from a value
very close to 1 at initialisation, reaches a maximum, and then begins
to decrease while simultaneously becoming more erratic. Furthermore,
the root-mean-square error and spread appear almost identical for all
lead times.

\section{Conclusions}   \label{sec:conclusions}

When analyzing (non-initialised) historical climate model experiments
the signal-to-noise paradox is often observed. This means that the
ratio of predictable components is greater than 1 ($R>1$) and that
the indistinguishable assumption is broken. This is usually seen as
a sign that the forced signal in the model is underestimated and that
some processes are badly represented. However, as we have shown this
interpretation does not necessarily hold for initialised forecasts. In
fact, {\em an idealized initialised ensemble forecast will progress from
a situation with $R>1$ for short lead times to a situation with $R=1$
for the longest lead times}.

The idealized initialisation enforces a truth-centered situation: the
model ensemble is centered around the observations at lead time 0 for all
initialisations. The ensemble mean is therefore situated closer to the
observations than a typical ensemble member (in particular for a large
ensemble). This is illustrated in Fig.~\ref{fig:schematic_simple}. The
correlation between the observations and the ensemble mean (predictable
component in observations) will therefore be larger than the typical
correlation between the ensemble mean and a single ensemble member
(predictable component in the model). Thus, for lead time 0 we will have
$R>1$ by construction. Note, that this is a geometric property and does
not depend on the physical models governing forecasts and observations.

The chaotic or stochastic dynamics in the model system will make the
truth-centered situation less applicable for long lead times due to
mixing. For the longest lead times the memory of the initialisation
is washed out, and we approach the indistinguishable situation,
where observations and forecasts can be considered independently drawn
from the same distribution. In this situation the ratio of predictable
components is 1 ($R=1$). In the same situation the predictable components
of observations and models are both close to zero giving large spread
in the ratio $R$.

The truth-centered idealized initialisation represents
an extreme limit.  In real forecasts there are many
methods for initialisations and some strive for a reliable
ensemble. However, these efforts are often not successful,
as discussed in subsection~\ref{sec:theory}\ref{subsec:models}.
In subsection~\ref{sec:numresults}\ref{subsec:relaxing} we demonstrated
that also for less truth-centered (over-dispersive), more reliable
initialisations we find $R > 1$. Note that $R > 1$ can be found for
quite reliable situations; see, for example, Fig.~\ref{fig:logistic_R}
for lead times around 6. This difference between $R$ and measures
of reliability is in agreement with the analytical results mentioned
in~\ref{sec:numresults}\ref{subsec:chaotic}.

The progression of $R$ from the initialisation to the longest lead times
differs between the chaotic models and the stochastic model. In the
chaotic models $R$ will increase from its value at initialisation due
to the exponential divergence of initial conditions characterizing such
models. For intermediate lead times $R$ will reach a maximum and then
begin to decrease towards 1. For the stochastic model $R$ will decrease
monotonically from its value at initialisation to 1 for the longest
lead times.  We note that chaos in the coupled atmosphere-ocean system
exists on many time scales beyond the synoptic scale: On the sub-seasonal
range, for example, related to regime behaviour~\citep{Hannachi2017}
and on interannual to decadal scales related to ocean eddies and heat
content~\citep{Serazin2017,Penduff2018}.

Including additional stochastic noise in the chaotic systems will make
the model ensemble approach the indistinguishable (reliable) situation
for smaller lead times as illustrated by plots (not shown) similar to the
middle panel in Fig.~\ref{fig:logistic_R}. This will decrease the value
of $R$ for all lead times, and the maximum will occur for smaller lead
times. But $R$ will still be larger than 1 at the shortest lead times.

In particular for decadal forecasts it is common practise to initialise
the system every year and use lead times of $0, 1, 2 \ldots$ years. This
means that the temporal structure of the forecast ${\bf f}^L_k$ is
different from that of observations ${\bf o}$. The observations will have
a fixed serial correlation (the AR1 coefficient, $cor(o_i,o_{i-1}))$,
while the serial correlation in the model, $cor(f^L_i,f^L_{i-1})$,
will depend on lead time. At lead time 0 it will be the same as for
observations while it will converge to zero (corresponding to white noise)
for long lead times (see for example Eq.~\ref{eq:ar1_coeff}). However,
we have confirmed that this is not related to the existence of the
signal-to-noise paradox.  Above, initialisations were made for every $t_1,
t_2, \ldots t_N $, using relatively small intervals.  We have repeated the
numerical experiments with the simple models with larger intervals between
the initialisations (e.g., $t_1, t_{101}, t_{201}, \ldots $). In this
case the observations are independent, and we have $cor(f^L_i,f^L_{i-1})
= cor(o_i,o_{i-1}) =0$, but we still find similar results for $R$ etc.
This is somewhat at odds with the explanation of the signal-to-noise paradox
put forward in~\citet{Mahmood2025b}.

In the analysis above, we have not applied any averaging over lead
times as if often used in practise. However, we have confirmed that such
averaging just results in a corresponding smoothing of the measures shown
in Figs.~\ref{fig:logistic_R},~\ref{fig:rest_R}, and~\ref{fig:AR1_R}
and is not important for the appearance of the signal-to-noise paradox.

Our main conclusion is that the signal-to-noise paradox arises naturally
in idealized initialised forecasts and does not necessarily indicate
model deficiencies. A recent study reported evidence for the existence
of the signal-to-noise paradox in perfect-model forecasts with a
climate model~\citep{Mahmood2025b}, partly consistent with our results.
An advantage of simple conceptual models is that they may allow deeper
insights into individual effects in a controlled setting, which may lead
to a more general understanding that extends across models (such as the
role of chaos explored in the present paper). Such insights are difficult
to establish firmly from comprehensive climate or weather models alone.
Comprehensive forecast systems may differ in many respects from the
simple model set-up considered in the present study: the model is not
perfect replica of the real weather or climate system, only some variables
are initialised, and the added noise is not symmetric and centered. In
addition, the number of forecasts or ensemble members may be too small
to overcome sampling noise, and long-term forecasts can be obscured by
trends. However, the presence of the signal-to-noise paradox even in
highly idealized systems offers an alternative interpretation that may
help explain some of the occurrences of the signal-to-noise paradox.

\appendix 
\appendixtitle{Derivations of analytical results for the AR1 model} \label{sec:stochastic}

To make analytical progress we need to express both $o_i$ and $f^L_i$
in terms of their common ancestor $o_{i-L}$ (see the schematic in
Fig.~\ref{fig:schematic}).  Repeatedly using Eq.~\ref{eq:ar1_model} gives
us the time development from $i-L$ to $i$. For the forecast we get
\begin{linenomath*}
\begin{align} 
f^0_{i-L} &= o_{i-L}  + \psi                                                                     \nonumber \\
f^1_{i-L+1} &= a_f o_{i-L} + \xi_{F,1} + a_F \psi                                                \nonumber \\
f^2_{i-L+2} &= a_f^2 o_{i-L} + a_f\xi_{f,1} + \xi_{f,2} + a_f^2 \psi                             \nonumber \\
f^3_{i-L+3} &= a_f^3 o_{i-L} + a_f^2\xi_{f,1} + a_f\xi_{f,2} + \xi_{f,3} +a_f^3 \psi             \nonumber \\ 
&\vdots \nonumber \\               
f^{L-1}_{i-1} &= a_f^{L-1} o_{i-L} + a_f^{L-2}\xi_{f,1} \ldots   + \xi_{f,L-1}  + a_f^{L-1} \psi \nonumber \\
f^L_{i} &= a_f^L o_{i-L} + a_f^{L-1}\xi_{f,1} \ldots   + \xi_{f,L}  +  a_f^L \psi      \label{eq:forecast}  
\end{align} 
\end{linenomath*}
and for the observations
\begin{linenomath*}
\begin{align}
  o_{i-L}   &= a_o o_{i-L-1} + \xi_{o,0}                                                        \nonumber \\ 
  o_{i-L+1} &= a_o o_{i-L} + \xi_{o,1}                                                          \nonumber \\
  o_{i-L+2} &= a_o^2 o_{i-L} + a_o \xi_{o,1} + \xi_{o,2}                                        \nonumber \\
  o_{i-L+3} &= a_o^3 o_{i-L} + a_o^2\xi_{o,1}+a_o \xi_{o,2} +\xi_{o,3}                          \nonumber \\
&\vdots \nonumber \\
  o_{i-1}   &= a_o^{L-1} o_{i-L} + a_o^{L-2}\xi_{o,1} \ldots   + \xi_{o,L-1}                    \nonumber \\
  o_{i}     &= a_o^L o_{i-L} + a_o^{L-1}\xi_{o,1} \ldots   + \xi_{o,L}                    \label{eq:obs} .
\end{align}
\end{linenomath*}
We have put the time in the subscripts on the noise terms $\xi_{o}$
and $\xi_{f}$ to indicate independence.

Now all the terms on the right-hand side of both Eq.~\ref{eq:forecast}
and Eq.~\ref{eq:obs} are independent, and we can use these equations to
relate $f^L_i$ and $o_i$ (ignoring covariances between independent terms).
For example, their covariance becomes equal to the covariance between
$a_o^L o_{i-L}$ and $a_f^L o_{i-L}$ which is $a_o^L a_f^L \sigma_o^2$.

A little more complicated, for the variance of $f^L$ we get from Eq.~\ref{eq:forecast}:
\begin{linenomath*}
\begin{equation*}
\begin{split}
 var(f^L) = a_f^{2L} \sigma_o^2 + [a_f^{2(L-1)} + a_f^{2(L-2)} +  a_f^{2(L-3)}  \ldots +1 ] \sigma^2_\xi +  a_f^{2L} \sigma^2_\psi
 \\ =  a_f^{2L} \sigma_o^2   +  \sigma^2_{\xi_f} (1-a_f^{2L})/(1-a_f^2) + a_f^{2L} \sigma^2_\psi  ,
\end{split}
\end{equation*}
\end{linenomath*}
where we have used $1+y+y^2 + \ldots +y^{n-1} = (1-y^n)/(1-y)$.
Observations follow an ordinary AR1 process so $\sigma_o^2 =
\sigma^2_{\xi_o} /(1-a_o^2)$.

After more such manipulations we get

\begin{itemize}

\centering
\item $cor(f^L_{i},f^L_{i-1}) = a_f^{2L}a_o \sigma_o^2/var(f^L)$ .

\item  $var(\overline{f^L}) = \sigma^2_o a_f^{2L}$ .

\item  $var(f^L-\overline{f^L}) = (1-a_f^{2L})/(1-a_f^2) \sigma^2_{\xi_f} + a_f^{2L} \sigma^2_\psi$ .

\item  $cor(\overline{f^L_{i}} \overline{f^L_{i-1}}) = a_o $.

\item  $cor(f_i^L,o_i)   = a_f^L a_o^L \sigma_o/\sqrt{var(f^L)}$.

\item $cor(\overline{f_i^L},o_i)   =  a_o^L$ .

\item $ cor(\overline{f_i^L},f_i^L)  =a_f^L \sigma_o/\sqrt{var(f^L)}$ .

\item  $R = cor(\overline{f_i^L},o_i)/cor(\overline{f_i^L},f_i^L) = (a_o/a_f)^L \sqrt{var(f^L)}/\sigma_o$ .

\end{itemize}

\vspace{1cm}
Note, that the above assumes that forecasts are initialised for
every  $t_1, t_2, \ldots N$.  If there are many time steps between
the initialisations, (e.g., $t_1, t_{101}, t_{201}, \ldots $) then
$cor(f^L_{i},f^L_{i-1}) = cor(o_t,o_{i-1}) =0$, while the other results
are unchanged.

\acknowledgments
This work were supported by the Danish state-funded National Centre for
Climate Research (NCFK) and by the Impetus4Change project funded by the
European Union's Horizon 2020 research and innovation programme under
grant agreement No 101081555.

\datastatement
No external datasets were used for the study.

\bibliographystyle{ametsocV6}
\bibliography{references_rev.bib}

\end{document}